%% file: main.tex
\pdfoutput=1
\documentclass[a4paper,UKenglish,cleveref,autoref,thm-restate]{lipics-v2021}

\hideLIPIcs
\nolinenumbers
\makeatletter
\def\copyrightline{\scriptsize\vtop{\hsize\textwidth\nobreakspace\par\@Copyright}}
\g@addto@macro\ps@headings{\let\@oddfoot\@empty}
\makeatother
\usepackage{booktabs}

\usepackage{isabelle,isabellesym}
\isabellestyle{it}
\def\isachardoublequoteopen{{\normalfont\ttfamily\char`\"}}
\def\isachardoublequoteclose{{\normalfont\ttfamily\char`\"}}

\newcommand{\rsyncable}{\texttt{\lpcode\font`\-=0 -{}-rsyncable}}

\input{generated/metrics-macros}
\input{generated/outcome-macros}
\input{generated/fidelity-macros}
\input{generated/labels-macros}
\input{generated/cost-macros}
\input{generated/pelle-macros}
\input{generated/agreement-macros}
\input{generated/topics-macros}
\input{generated/phases-macros}

\title{Directing an AI Agent to Verify Deployed C: A Case Study on GNU Gzip in Isabelle/HOL}

\author{Tjark Weber}{Uppsala University, Uppsala, Sweden}{tjark.weber@it.uu.se}{https://orcid.org/0000-0001-8967-6987}{}
\titlerunning{Directing an AI Agent to Verify Deployed C}
\authorrunning{T. Weber}
\Copyright{Tjark Weber}



\supplement{The verified development (C code, Isabelle theories, tests, the
patch to AutoCorres2) is available at
\url{https://github.com/tjark/gzip-verified}. The definitions of the message
classes and topics are ancillary files of this arXiv submission.}

\acknowledgements{The work was supported by the Swedish Research Council (grant \mbox{2024-05195}). The computations were enabled by resources in project UPPMAX~2026/1-338 at Uppsala University.}

\AtBeginDocument{\hypersetup{pdfsubject={}}}

\begin{document}

\maketitle

\begin{abstract}
We report on a verification project in which an AI coding agent wrote all proofs, the formal specification and the theorem
statements; the latter two were then refined in dialogue with a human. The verified
code is the compressor and the decompressor of GNU Gzip~1.15, without its handling of files: C code from
the early 1990s that follows Gzip's sources except where the verification
tools required a change. In
Isabelle/HOL with AutoCorres2, the agent proved that
compression at every
level decompresses to the input and that the decompressor, on valid and
invalid input alike, terminates without undefined behaviour and
succeeds exactly when the input is valid according to a formal
specification of RFC~1951 and RFC~1952. The development comprises
\NThyLines{} lines, holds for five architectures, and took
six weeks, with \NHumanMsgs{} short messages from the human.

We study how the work was carried out. From the session transcripts we
classify these messages and measure the
agent's time. Of \NActiveHours{} agent-active hours, the model was generating for
\NModelHours{}, and for about \NCheckHours{} the agent was waiting for proof
checking. We describe where the agent failed and what it found along the
way: dead code and undefined behaviour in
Gzip, and bugs in the verification tools. In this project, proof effort did
not limit the result, as every strengthening that the human requested was
proved. This suggests that compromises commonly made to save proof effort,
such as simplified code, restricted inputs and convenient assumptions, need
not be forced by cost, and that the expertise required shifts from
constructing proofs to judging theorem statements.
\end{abstract}

\section{Introduction}\label{sec:intro}

Language models are now evaluated on how many lemmas of a benchmark they
can prove~\mbox{\cite{baldur,thor}}. For interactive theorem proving, a different
question is becoming more pressing: what a verification project looks
like when an agent that can edit files and run the proof assistant
writes all the proofs, which parts of the work remain with the
human, and what the proof assistant has to provide. Two recent reports
describe projects of this kind. One is a port of CompCert's~\cite{compcert} correctness
proof, for one target architecture, to another
proof assistant~\cite{compcert4lean}: the statements to be proved existed, and
their translations could be checked against the originals. The other is a
very large collection of proofs about compiled
libraries~\cite{anthropic-fv}. Most of them show that no input of less than
64\,MiB makes a fuzzing entry point of a library crash or fail an
assertion, a statement that is derived mechanically from the entry point. For zlib, an agent also wrote a formal specification from RFC~1950~\cite{rfc1950}; the report notes
that a proof checker cannot tell whether a specification matches reality. In both projects, what to prove
was thus largely given.

This paper studies a project in which what to prove was open at the start.
It asks what the human contributes when an agent writes the
specification, the theorems and all proofs, and answers with measurements.
Within six weeks, an AI coding agent (Claude Code~\cite{claudecode}, mainly with the model Claude Opus~5.5) verified the compressor and the decompressor of GNU
Gzip~1.15~\cite{gzip} in Isabelle/HOL~\cite{isabelle} with AutoCorres2~\cite{autocorres2},
directed by one human with experience in interactive theorem proving. The
agent wrote the adapted C code, the tests and an Isabelle development of
\NThyLines{} lines: specification, definitions and proofs. The human wrote \NHumanMsgs{} messages, \NHumanWords{} words in all,
and no proof, C code or test.

What to prove about Gzip was not decided in advance, and not by the human
alone. The initial request was one sentence, which asked the agent to
``verify compression and decompression'' at Gzip's fastest level. The
agent then wrote the proofs and also what they are about: a formal
specification of the DEFLATE format, which it derived from RFC~1951~\cite{rfc1951}, the
statements of the theorems, and their assumptions. In the first phase of the project
(\cref{sec:course}), the human's input to all of this was little more than
``continue''. The specification and the theorems reached their final form
later, through interaction: the human asked why an assumption was needed,
decided where the specification should follow Gzip and where the RFC,
and asked for what the first theorems did not cover: the gzip file format
of RFC~1952~\cite{rfc1952}, which the agent then specified as well, and
further inputs and options. So
the artefact that a verification is judged by, its specification, was
itself generated by the AI and then refined in dialogue. Isabelle
guarantees that the theorems hold of the code. Whether the specification
describes the gzip format, and whether the theorems say what one would
want to know about Gzip, was for the human to judge, and that judgement
was the human's main contribution.

A verified Gzip is a result in its own right, but in this paper Gzip
serves mainly as a benchmark. It is a good one for four reasons. Its main correctness property is short and easily judged: decompressing the compressed data gives back the input. Its format
is fixed by two published specifications, RFC~1951 and
RFC~1952, that are independent of the code, so
``valid input'' has a meaning. A single call compresses or decompresses a complete input, so its theorems need no protocol for a caller,
as a streaming library would, and the \texttt{gzip} program that
most Linux distributions ship is a reference against which every change to the code can be
tested. It is also the kind of code that formal verification rarely
reaches: full of global state, macros
and index arithmetic, optimised for thirty years, and large enough, at
about 2\,700 lines of code, to be a serious challenge. 

\subparagraph*{Contributions.}
\begin{itemize}
\item \emph{A data point on feasibility} (\cref{sec:result}): functional
  correctness and totality of deployed C against a specification of
  two RFCs. An agent
  wrote the specification, which is executable and makes no reference to Gzip's
  code, and the theorem statements and proofs. The specification records
  where Gzip deviates from RFC~1952.
\item \emph{A quantitative account of the process}
  (\cref{sec:process}), computed from the complete session
  transcripts and other records: sessions, agent-active time, tool use, tokens, compute and
  an estimate of the cost. It attributes every hour of the agent's time to
  the model, to proof checking or to other tools, and gives time and
  messages for each of five phases.
\item \emph{A classification of all human input} (\cref{sec:human}) into
  seven classes, and of the messages that direct the work into seven
  topics, with its change over the phases of the project. It tells how
  much of the human's input shaped the result, and which expertise was
  required.
\item \emph{Observations for the ITP community}: how the agent made
  batch proof checking workable without an interactive interface, and what it cost
  (\cref{sec:agent}); which failures recurred, and which standards the agent
  did not hold unprompted (\cref{sec:failures}); what was
  left for the human to validate, and where the tools held the project
  back (\cref{sec:discussion}).
\item \emph{Incidental findings} (\cref{sec:findings}): dead code and three instances of undefined
  behaviour in Gzip, and three bugs in the verification tools that
  the agent diagnosed and patched.
\end{itemize}

\noindent
\Cref{sec:setting} first describes the tools, the agent and the task;
\cref{sec:related} discusses related work.
The supplementary material contains the verified C code, the Isabelle
theories, the tests, the patch to AutoCorres2 that the build requires, and
the definitions of the message classes and
topics used in \cref{sec:human}.

\section{Setting}\label{sec:setting}

\subparagraph*{Tools.} The C code to be verified is translated into Isabelle/HOL by the
C-to-Isabelle parser~\cite{tuch-c-parser} of the seL4 project~\cite{sel4}, in the
version that is part of AutoCorres2. The parser accepts a subset of C and inserts a
guard for every operation whose behaviour C leaves undefined: out-of-bounds
and misaligned accesses, signed overflow, and so on.
AutoCorres2, the successor of
AutoCorres~\cite{autocorres-pldi14}, abstracts the
translation into a monadic program over a typed heap and proves the
abstraction correct. We reason with its predicate \isa{runs{\isacharunderscore}to}:
\mbox{$f$\ {\isasymbullet}\ $s$\ \isasymlbrace$Q$\isasymrbrace} states that $f$, started in state~$s$, terminates
without failing a guard, and that every result~$r$ and final state~$t$
satisfy $Q\,r\,t$. Termination and the absence of undefined behaviour are
thus part of every theorem. AutoCorres2 supports five architectures (32-bit
ARM with and without hypervisor extensions, 64-bit ARM, 64-bit RISC-V and
x86-64), which differ in the sizes and signedness of
C's types.

\subparagraph*{The agent.} Claude Code is a general coding agent: a language
model in a loop with tools for running shell commands and for reading and
editing files. It ran in a desktop application on the human's workstation
(32\,GiB of memory), mainly with the model Claude Opus~5.5. It
had shell access to the project folder, which held a checkout of Gzip, the
repository of the artefact and a working copy for proof development, and
in the later phases to a compute cluster. Two \emph{skills}, short written
instructions that the agent loads on demand, gave general advice on proof work in Isabelle and described how to use the cluster.  Two kinds of notes carried knowledge across sessions
and across \emph{compactions}, in which the agent replaces a full
context by a summary: memory files, \NMemoryFiles{} by the end of the project, which hold
the human's principles, design decisions, build procedures and proof
pitfalls, and plan files for the larger steps. The agent wrote, read and updated these notes on its
own.

\subparagraph*{The task.} The project was preceded by an experiment. In a
separate session before the
work on Gzip, the agent was asked to write a simple lossless
compressor in C\@. It chose run-length encoding, and was then asked to verify
its code with AutoCorres2. It reported success 70 minutes after the first
message. This baseline, about 60 lines of C code and seven human messages, is not part
of the statistics below. After a question about Gzip's code, the work on Gzip started with this
request:
\begin{quote}\small
``Assuming compression level 1 and other options/flags as suitable to
simplify the code path, verify compression and decompression in Isabelle2026
using the AutoCorres2 framework.''
\end{quote}
From there the human extended the task one step at a time
(\cref{sec:process}). The agent was given no plan for the project as a
whole: it learned of each goal when the human set it, and of the standards
that the artefact (\cref{sec:result}) now meets when the human stated them, often in reaction to
what it had produced.

\section{The Verified Artefact}\label{sec:result}

\subsection{The code}\label{sec:code}

The verified code follows the sources of Gzip~1.15, file by file, with
their comments and layout, and includes gnulib's slice-by-8
CRC-32~\cite{gnulib}. In total it has
\NCCodeLines{} lines, not counting comments and blank lines. A line-by-line
comparison with the originals shows how much was changed: of the \NCComparedLines{} lines of code in files that have an original in Gzip
or gnulib, \NCUnchangedLines{}~(\NCUnchangedPct\,\%) are verbatim lines of
that original; the rest are changed lines. The other 372 lines, a
generated CRC table and a short file that includes the others, have no original.

The differences follow
nineteen \emph{change rules}. They fall into three groups.
\emph{Scope and environment:} the decompressors for the four other formats that Gzip reads (zip, pack, LZW and LZH) are removed, as is code that compression and decompression do
not use, and files and the operating system are replaced by
memory buffers, so the entry points are
\mbox{\texttt{zip(in, n, out, cap, work, name, stamp)}} and
\mbox{\texttt{unzip(in, n, out, cap, work)}}: an input of \texttt{n} bytes,
an output buffer of \texttt{cap} bytes, work space for Gzip's large arrays and, for~\texttt{zip}, the file name and time stamp to store. The theorems therefore cover Gzip's compressor and decompressor; its
handling of files and options is outside their scope. \emph{Memory:} Gzip's large global arrays become buffers that the caller supplies, pointers into them become indices, and \texttt{malloc} in the construction of decoding
tables becomes allocation from a fixed pool. \emph{The parser's C subset:}
expressions with side effects are split into statements, a union becomes
two fields, compound literals and string literals are replaced, and \texttt{huft\_build}, which builds the decoding tables, is split into helper functions. The last two groups reflect limits of the C-to-Isabelle parser and of
AutoCorres2. Apart from the removal of other formats, each rule comes with an informal argument that it preserves Gzip's behaviour.

\subsection{The specification}\label{sec:spec}

The specification (\cref{tab:size}) consists of the definition of
decompression, a functional program in HOL of 429 lines, and of auxiliary
theories: an abstract description of the bits that a compressor emits,
proved to decompress to the input and used to prove the round-trip
theorem (\cref{sec:theorems}),
lemmas about canonical codes, and tests. Only the definition of
decompression occurs in the main theorems. It follows RFC~1951 (bit order, canonical Huffman
codes, stored, fixed and dynamic blocks) and RFC~1952 (header with optional
fields, CRC-32 defined bit by bit, length of the data). A gzip file may consist of several
such compressed streams in sequence, called \emph{members}. The program defines the functions
\isa{gunzip} for one member and \isa{gunzip{\isacharunderscore}all} for a whole file; both
return \isa{None} on invalid input. Where RFC~1951 is silent, for instance
on incomplete Huffman codes, the specification accepts what Gzip accepts.
Like Gzip, it deviates from RFC~1952 in three documented ways:
it accepts the magic number of early Gzip versions; after the first member
it ignores data that does not start with a magic
number; and a single nonzero byte after a member is an error. Unlike Gzip, it accepts only the gzip format. The theorems are only as good as this specification. It is therefore
evaluated
in Isabelle on streams from Gzip's test suite, Gzip-compressed streams of all three block types, and
hand-made valid and invalid streams.

\subsection{The theorems}\label{sec:theorems}

There are three main theorems. Each is about the AutoCorres2 abstraction
of a C function, which is written with a prime (for instance, \isa{zip{\isacharprime}} for
\texttt{zip}); a global variable of the C program, such as \texttt{level},
becomes a field of the state with two primes
(\isa{level{\isacharunderscore}{\isacharprime}{\isacharprime}}). The first theorem is the round trip, the main statement that a human
has to read and judge. We show it as proved, except that the types of variables and the names of
assumptions are omitted:
\input{generated/zip_round_trip}
Apart from bounds on the input size, which exclude the overflows of \cref{sec:findings}, the assumptions say that the input buffer holds \isa{inp}
(\isa{bytes{\isacharunderscore}at}); that the buffers are valid and disjoint (\isa{zip{\isacharunderscore}mem});
that a file name to be stored, if any, is a valid string (\isa{name{\isacharunderscore}ok});
that the compressor's tables and Huffman trees are in a state that Gzip establishes
(\isa{etabs{\isacharunderscore}ok}, \isa{descs{\isacharunderscore}ok}, \isa{ct{\isacharunderscore}ready}); and that the level is between 1 and~9. The conclusion says that \texttt{zip}
returns success and that there is a gzip member \isa{cs} which the
specification decompresses to the input and whose length is bounded by a
function of the input length (\isa{zip{\isacharunderscore}bound}). The output buffer holds \isa{cs}, or
its longest prefix that fits, with a flag that is set exactly when
\isa{cs} does not fit. Moreover, \texttt{unzip}, run on \isa{cs} in any
state with valid and disjoint buffers and the decompressor's tables at their initial values
(\isa{unzip{\isacharunderscore}pre}), returns success
and reproduces the input, again as far as it fits.

The second theorem, \isa{unzip{\isacharprime}{\isacharunderscore}correct}, states that in such a state, on every file
\isa{cs} that the specification accepts, which may have several members and
optional header fields, \texttt{unzip} returns success and writes the specified
output, provided that the output has fewer than $2^{63}$ bytes. The third
theorem, \isa{unzip{\isacharprime}{\isacharunderscore}iff}, drops the assumption that the input is
valid: on any input \isa{cs} of up to
$2^{51}$ bytes, \texttt{unzip} terminates, has no undefined
behaviour, and succeeds exactly when the specification accepts \isa{cs}; it
then writes the specified output.

The theorems deliberately do not say which of the many valid encodings the
compressor chooses, nor which error code the decompressor returns on which
invalid input. These are Gzip's choices. To state them, we would need an
exact model of Gzip in HOL: a transliteration about as long as the code,
which could be validated only against Gzip's sources and would need a
refinement proof for every function. The theorems instead relate the
compressor to the decoder of the RFCs, which is short and independent of
the code: whatever \texttt{zip} emits decompresses to the input.

The conditions on the tables and trees are assumptions because the theorems are about
arbitrary states. We also prove the three theorems from program start. The variants first run the initialisers of the global variables, and for the compressor then set the level and enable or
disable \rsyncable{} (an option under which a local change of the input changes the output
only locally). They assume of the tables only that they are allocated, and of the compressor's
Huffman trees only that they are zero, as C guarantees at program start.

Strictly, these theorems speak about every result of a run. AutoCorres2 models a local variable whose address is taken by assuming
that stack space for it is free; otherwise the function has no result, and the theorems hold trivially. We therefore also prove that results exist:
\texttt{zip} always has one, and \texttt{unzip} has one whenever five words are free for these variables.
Other uses of the stack are not modelled.
Finally, for a valid placement of the tables and the stack, we show that the assumptions of the theorems can be met and prove one concrete case end to end:
\texttt{zip} on a three-byte input followed by \texttt{unzip} on its output returns that
input.

The assumptions of the theorems were progressively weakened during the work,
but the bounds on the input size are not tight.
All theorems hold for all five architectures supported by AutoCorres2.

\subsection{The proofs}

Isabelle checks the proofs, so nobody needs to read them to rely on the theorems. We therefore only outline
what the agent had to design. Every C function has a theorem of total correctness about its AutoCorres2 abstraction, stated with \isa{runs{\isacharunderscore}to} (\cref{sec:setting}).
The proofs relate the C state to abstract values through
invariants that quantify over ghost values, and every loop has an invariant
and a measure. Three examples show the kind of reasoning. For the decompressor, the linked decoding tables built by
\texttt{huft\_build} are proved to implement the canonical code of the
specification, also for the incomplete codes that Gzip accepts, and the
table pool is proved large enough for any input. For the compressor, the construction of
length-limited Huffman trees is verified with a ghost forest, including the
step that repairs over-long codes, and the hash chains over the sliding
window carry an invariant over a ghost set of inserted positions that
survives the periodic shift of the window. For the checksum, gnulib's
table-driven CRC is proved equal to the specification's
bit-by-bit CRC-32. The agent also chose
how to use the tools: it wrote the specification as an executable program (\cref{sec:spec}), and it divided large functions and the session for
checking (\cref{sec:agent}). \Cref{tab:size} gives the size of the development. It builds in about 19 minutes per architecture on 8~threads; for 14 of these minutes, %
 the C-to-Isabelle parser and
AutoCorres2 translate the C code.

\begin{table}[t]
\centering\small
\caption{Size of the Isabelle development. Theorems include lemmas and corollaries.}
\label{tab:size}
\input{generated/size-table}
\end{table}

\subsection{Trusted base and tests}\label{sec:tests}

The theorems are about the verified code. A reader who wants to rely on
them for a program built from that code has to trust Isabelle and the
C-to-Isabelle parser's semantics of C and, as for any verification at the
source level, the C compiler. We have not attempted to close the gap to
the binary, for instance by translation validation~\cite{sewell-tv}.
AutoCorres2's abstraction need not be trusted, since it is proved correct.
The development builds on
AutoCorres2 with the patch of \cref{sec:findings}; the two bugs in the
C-to-Isabelle parser that are reported there concern constructs that the verified code does not use. In addition, the reader has to read the
statements of the theorems they want to rely on, with the definitions these use. Everything
else, in particular the proofs of all \NLemmas{} theorems, is checked by
Isabelle.

The theorems carry over to Gzip as far as the verified code behaves like it. The change rules
(\cref{sec:code}) document every difference between the two; the evidence for their informal arguments comes from extensive tests. In a test harness of
\NTestLines{} lines, mostly Python, they compile the verified C code, run it
and compare its behaviour with that of the system's Gzip: the compressed bytes at
every level, the decompressed bytes, the exit status, the kind of error that
Gzip reports and the output before an error. They run Gzip's own test suite and 27~generators of inputs, among them files of up to 120\,MB, damaged and
truncated streams, concatenated members, hand-made DEFLATE streams and
inputs aimed at the ends of Gzip's buffers. The
verified code passes all tests. They execute 98\,\% of its executable lines
and take 95\,\% of its branch outcomes. On inspection, the rest
cannot be reached; it consists mostly of defensive checks
that never fire and of error paths, such as a failed allocation, that our
changes exclude. Mutation
testing checks that the tests notice wrong changes to the code: in random
samples of 1\,500 one-line mutants, the tests fail on every mutant that
compiles, except those that, as far as we could determine, behave identically.

\section{The Process}\label{sec:process}

All numbers in this and the next two sections were computed from the session
transcripts of Claude Code, the cluster's accounting records and the
repository. The transcripts record every message, tool
call and tool result with a time stamp. Forked and continued sessions
repeat earlier records; we count each record only once. The analysis covers
all work on the artefact: the verified code, the specification, the proofs
and the tests. It excludes the earlier session with the
run-length encoder (\cref{sec:setting}) and the writing of this paper.

\subsection{Course of the work}\label{sec:course}

\begin{table}[t]
\centering\small
\caption{Phases of the project: agent-active hours (\cref{sec:volume}),
human messages and their classes (T~task, D~decision, R~review, Q~question,
G~go-ahead, O~operations, I~interrupt; \cref{sec:human}).}
\label{tab:phases}
\input{generated/phases-table}
\end{table}

\Cref{tab:phases} shows the course of the work. We divide it into five
consecutive phases; each of the first four begins where the human set a new
main objective. In P1 the agent extracted the part of Gzip that is needed for
compression level~1, which uses the simpler of Gzip's two compression loops, into one C file, wrote the DEFLATE specification, and
verified the decompressor, the compressor and their round trip in a single
long session. This is the largest piece of proof work in the project, and
the human's input to it was almost entirely
``continue'' and restarts after the application had been closed. In P2 the proofs were
extended to all compression levels, the code was restructured to mirror
Gzip~1.15, and the differential tests and the
repository were created. P3 widened what the
theorems cover: the five architectures, the gzip header and trailer (RFC~1952) with gnulib's CRC code, a second
variant of a match routine that searches for repeated strings, which Gzip uses
on some RISC-V processors, \rsyncable{}, invalid input and
files of several members. P4 began with the request that the code be
identical to Gzip's as far as possible. Gzip's original sources were
restored wherever the tools allow it, the known behavioural
differences to Gzip were removed, and the assumption that the output
buffer is large enough was replaced by a model of what the code does when
it is not. A probe then showed that parts of two
change rules were not forced by the tools after all; reverting them
uncovered a bug in AutoCorres2 (\cref{sec:findings}). P5 collects the changes made to the artefact while this paper was
written, including two extensions of the tests (\cref{sec:tests}) and further theorems (\cref{sec:theorems}). The objectives of the phases overlap: the human raised fidelity to Gzip in every
phase from P2 on.

The first theorem, for level~1 and with strong assumptions, was
complete after 52 of the \NActiveHours{} agent-active hours and 37 of the
\NHumanMsgs{} human messages. The larger part of the agent's time, and
more than nine tenths of the human's messages, went into strengthening this result: more levels,
inputs and architectures, the gzip file format, weaker assumptions, and
code that follows Gzip's sources. The human initiated nearly all of these steps, most by asking for them,
some by choosing among options that the agent had laid out.

\subsection{Volume, time and cost}\label{sec:volume}

\begin{table}[t]
\centering\small
\caption{The project in numbers.}
\label{tab:numbers}
\begin{tabular}{@{}lr@{\qquad}lr@{}}
\toprule
\multicolumn{2}{@{}l}{\emph{Agent}} & \multicolumn{2}{@{}l}{\emph{Human}}\\
\cmidrule(r{2em}){1-2}\cmidrule{3-4}
sessions (subagent runs) & \NSessions{} (\NSubagentRuns) & messages & \NHumanMsgs\\
context compactions (1M-token window) & \NCompactions & words in total & \NHumanWords\\
agent-active hours & \NActiveHours & median words per message & \NHumanWordsMedian\\
\quad model generating / proof checking & \NModelHours{} / \NCheckHours & longest message (words) & \NHumanWordsMax\\
longest stretch without human input (h) & \NLongestAutonomous & &\\
tool calls & \NToolCalls & &\\
\quad of which shell commands & \NShellCalls{} & \multicolumn{2}{@{}l}{\emph{Result}}\\
\cmidrule{3-4}
output tokens (millions) & \NOutputTokensM & lines of C code & \NCCodeLines\\
cache-read tokens (billions) & \NCacheReadTokensB & lines of Isabelle & \NThyLines\\
cost estimate at list prices (\$) & \NCostTotal & lines of test harness & \NTestLines\\
cluster jobs (core-hours) & \NPelleJobs{} (\NPelleCoreHours) & repository commits & \NCommits\\
\bottomrule
\end{tabular}
\end{table}

\Cref{tab:numbers} summarises the measurements. We measure time as
\emph{agent-active time}: the time in which the agent was working or
waiting for a tool or a build that it had started itself. Every record in a transcript has a time stamp. We attribute the
time between two consecutive records to what the later one reports: output
of the model, the result of a tool, or the end of a background task. Time
that ends with a message from the human is not counted, nor are
interruptions. This gives \NActiveHours{} hours. Only \NModelHours{} of them
(\NModelPct\,\%) are the model's. For \NCheckHours{} hours~(\NCheckPct\,\%) the agent waited for proof checking, that is, for
Isabelle builds on the workstation or on the cluster. Other tools account for the
remaining \NOtherToolHours{} hours. Agent-active time is not the human's
working time, which the transcripts do not record. The agent often continued for hours without input. The longest stretch between two human messages is
\NLongestAutonomous{} agent-active hours, and
stretches of at least one hour account for \NAutonomousShare\,\% of the time.

The model produced about \NOutputTokensM{} million output tokens. Its input
came almost entirely from the prompt cache (\NCacheReadTokensB{} billion
tokens), because every turn of a long session reads the conversation so
far. The work was done under a subscription. At the provider's list prices for API use, the same tokens would have cost about
\$\NCostTotal. This estimate excludes compute for cluster builds, which used
about \NPelleCoreHours{} core-hours at negligible cost, and the human's time.

\subsection{How the agent worked with the proof assistant}\label{sec:agent}

Of the agent's tool calls, \NShellPct\,\% are shell commands. The agent wrote and changed files, theories among them, mostly with
small scripts, \texttt{sed} and here-documents (about \NFileEditCmdsApprox{} commands), and less often with its built-in tools (about \NBuiltinEditCallsApprox{} calls). It checked the
theories by command-line builds of the session; about \NIsabelleCmdsApprox{} commands invoke Isabelle. %
 An interactive interface to Isabelle for agents, PIDE~MCP~\cite{pide-mcp}, had not been
released for Isabelle2026 at the time of the work; an earlier version could not load
AutoCorres2, and the agent used it only for small experiments in pure
HOL (\NPideCalls{} calls). The proofs were thus developed without stepping through them: the agent wrote a proof, built the
session or, on the cluster, re-checked a single theory in an allocation
that it kept open, read the error message or the failed goal in the build's output, and tried
again. This limits what the \NCheckHours{} hours of proof checking tell. An
interactive interface re-checks only what follows a change, where a batch
build starts again at the beginning of the theory, so part of these hours
is a cost of the setup. To make batch checking workable, the agent chose to apply three practices on its own.

\emph{Dividing the work for batch checking.} The agent did not verify Gzip's large functions in one piece. It folded
parts of these functions into definitions, at which AutoCorres2's verification
condition generator stops. During development, the agent also kept the
theories in a chain of Isabelle sessions, each built on the stored heap of
the one before, and put new work into a small session at the end. A build
then re-checked only that session.

\emph{Bisection.} A looping proof step shows as a timeout.
The agent found such steps by building a theory with
proofs replaced by \isa{sorry}, or by truncating it.
From P4 on, a watcher cancelled a cluster build when a
proof command ran for 60 seconds, a limit set by the human. Usual causes
were conditional simplification rules,
conversions between words and numbers, equalities of
record updates in different orders, and automation with quantified facts
in scope.

\emph{Notes on pitfalls.} The agent recorded each such cause in its memory
files. The notes
grew into a list of several dozen pitfalls that are specific to this
combination of tools: for instance, on the 32-bit architectures casts between \texttt{unsigned}
and \texttt{unsigned long} are the identity, so that rewrite rules about
them make the simplifier loop.

\section{Where the Agent Failed}\label{sec:failures}

A proof that fails in a build and is then repaired is part of the normal workflow. Here, we mean
something else by a failure: a recurring problem that cost much time, or a shortcoming that the agent did not notice. Neither can lead to a false theorem, as Isabelle checks every proof, but the second kind can affect what the theorems mean for Gzip.

\emph{Looping and slow proof steps.} These recur throughout the
transcripts. A hanging build tells nothing until it times out,
and finding the step cost further builds (\cref{sec:agent}).

\emph{Resource management.} Parallel builds exhausted the workstation's
memory and crashed the machine or the application several times. The crashes stopped
when the human imposed a memory limit and a rule of one local build at a time.
Prover processes that kept running after interrupted builds remained a
problem until the builds moved to the cluster.

\emph{Fidelity.} Unprompted, the agent did not keep the adapted code as
close to Gzip's sources as the tools allow: its first versions diverged in structure and naming.
The restoration of Gzip's sources in P2 and P4 happened on request, and the
probe at the end of P4 (\cref{sec:course}) showed that even then parts of
two change rules were not forced by the tools.

\emph{Assumptions.} The first theorems had assumptions that were convenient
for the proofs, for instance that the output buffer is large enough. The
agent weakened a few on its own; most were weakened or removed
after the human asked why they were needed (\cref{sec:human}).

\emph{Claims.} The human's review caught statements in the documentation
that were imprecise or claimed too much (\cref{sec:human}). An example is the description of a variant of the match
routine that reads two bytes at a time. Only when the human questioned it
was the variant found to violate C's strict aliasing rule (\cref{sec:findings}).

Looping proof steps and resource management are problems of engineering
that better tooling would remove. The failures of fidelity, of assumptions
and of claims differ in nature:
no build or test fails because of them. When prompted, the agent examined them,
but it did not raise them itself.

\section{The Human's Input}\label{sec:human}

\subsection{Classification}

Every message that the human typed in the \NSessions{} sessions was assigned
exactly one of seven classes (\cref{tab:labels}). The classes distinguish
what a message does: set a task, decide, review, ask, let the agent
proceed, or deal with the environment. They are independent of its topic. Apart from the eight interrupts, %
which the transcripts mark as such,
each message was classified by three subagents independently. A message receives the label that at least two of
them chose. All three agreed on \NLabelUnanimous{} messages and two on the
other \NLabelMajority{} (Fleiss' $\kappa = \NLabelKappa$). %

The \NTopicJudged{} messages of the
classes that carry direction (tasks, decisions, review and questions) were
classified a second time, by topic, using the same method
(\cref{tab:topics}). Here all three classifiers agreed on \NTopicUnanimous{}
messages and two on the other \NTopicMajority{} ($\kappa = \NTopicKappa$).

Since the classifiers are instances of
one model, their agreement shows that the definitions can be applied
consistently, but it is not an independent check of the labels. The human, who wrote the
messages, reviewed the definitions and a sample of the labels; no second
annotator was involved. The definitions of the classes and topics are available in the supplementary material. The messages themselves are not published. They were written as working notes, and many can be understood only in the context of the agent's output, which includes private information about the human's machine and accounts.

\begin{table}[t]
\small\setlength{\tabcolsep}{4pt}%
\begin{minipage}[t]{0.53\textwidth}
\centering\setlength{\tabcolsep}{3.4pt}%
\caption{Human messages by class, with median words and agent-active hours that followed.}
\label{tab:labels}
\input{generated/labels-table}
\end{minipage}\hfill
\begin{minipage}[t]{0.44\textwidth}
\centering
\caption{Topics of the messages of the classes T, D, R and Q.}
\label{tab:topics}
\input{generated/topics-table}
\end{minipage}
\end{table}

\subparagraph*{Tasks.} New pieces of work that the agent had not
offered. Every extension of the scope belongs here or was chosen from a
list that the agent had compiled: all levels, the move to Gzip~1.15, the
five architectures, the gzip header and trailer (RFC~1952), gnulib's CRC, the second match
routine, invalid input, several members, the review of the code against
Gzip's sources, and output overflow. The class also contains housekeeping,
such as licence headers.

\subparagraph*{Decisions.} Choices between options that the agent
laid out and that differ in substance. Examples: to generalise the proof
about decoding tables to incomplete codes, and not to add a check that Gzip
does not have; to let the specification accept an old magic number that Gzip
accepts; to prove a property of the flush at end of input by an
argument, and not to change the C code. Here the human's input
comes closest to proof direction.

\subparagraph*{Review.} Critique of the agent's work.
Most of it concerned fidelity to Gzip, for instance:
\begin{quote}\small
``Yes, restructure it to mirror Gzip as closely as possible, both in
structure and naming. Any differences should be necessitated by
AutoCorres2.''
\end{quote}
The rest concerned the statements of results, naming and sentences in the
documentation that were imprecise or claimed too much.

\subparagraph*{Questions.} Requests for explanations: whether an
assumption of the main theorem is needed, what Gzip does when it is
violated, whether an error case of the decompressor can occur. Several
questions led to stronger results. The answer to the last one was a proof
that the case cannot occur. A question about a new bound on the input size
led to the finding that Gzip's count of compressed bits overflows
(\cref{sec:findings}).

\subparagraph*{Go-ahead.} ``Continue'', ``Commit and push'',
``What's next?'', ``Try again'', and ``yes'' when the agent asked whether to go on. In P1 the agent asked for confirmation after each larger step,
until the human told it not to stop before the verification was complete.

\subparagraph*{Operations and interrupts.} The
environment: \NKwRestart{} messages report that the application had been
closed or that the machine had crashed or run out of memory; others set
memory limits, moved the builds to the cluster, or paused the work.

\subsection{Results}

We note three things. First, the classes that carry direction
(tasks, decisions, review and questions) make up \NDirectingMsgPct\,\% of the messages and
\NDirectingWordPct\,\% of the words. These \NDirectingWords{} words are the human's written contribution to a
development of \NThyLines{} lines of Isabelle.

Second, the last column of \cref{tab:labels} counts each stretch of
the agent's work for the last human message before it. Go-aheads
are followed by 66 of the %
\NActiveHours{} hours. They were the occasion of this work, not its cause:
the human set a task, the agent answered with a plan or a
question, and the work began with the human's ``continue''.

Third, the distribution changed over time (\cref{tab:phases}). P1, the first round trip, needed 37~messages, of which only
one is a task. P2 has 30~tasks and 17~reviews:
the human's standards entered when the artefact was prepared for release. In P3, more than half of the messages are
go-aheads and operations, as the builds
were moved to the cluster. P4 has 13~tasks and 17~decisions. Its first task, the review of the code
against Gzip's sources, left the human to decide on each difference. P5 has the
most messages per agent-active hour, \NPhaseFiveMsgs{} for \NPhaseFiveHours~hours: while the
paper was written, the human examined what it claims.

The topics of the messages that carry direction (\cref{tab:topics}, ordered by
distance from the proofs) show that the human said what is
required of the artefact, not how anything is to be proved. In P4 the human formulated four principles: the code is Gzip's code, with every
difference documented; it behaves exactly like Gzip, which tests
demonstrate; the proofs establish the round trip and the rejection of
invalid input with assumptions as weak as possible; and the proofs do not
attempt properties that need substantial modelling beyond the RFCs.
None of the \NTopicJudged{} messages is about
proof method: none names a proof technique, an invariant or a
tactic. Four concern the structure of proofs, for example whether to compose a lemma about the initial values of the tables with the main theorems. A further \NTopX{} concern checking time, warnings of the Isabelle
linter~\cite{isabelle-linter}, and layout and names in the proof text.
Documentation, which includes the wording of claims, is the largest topic
in every class, followed by the theorems with their scope (\NTopS{} messages) and the C code (\NTopC).
The
human's knowledge of verification showed mainly in the questions asked: whether an assumption
was necessary, whether a difference to Gzip was forced, whether a sentence was exact.

\section{Incidental Findings}\label{sec:findings}

\subparagraph*{Undefined behaviour in Gzip.} We found three instances. Two
are overflows of counters: Gzip counts compressed bits and decompressed
bytes in signed 64-bit variables, and nothing bounds either sum. Once a count reaches $2^{63}$,
the addition overflows, which is
undefined behaviour in C\@. The first surfaced when the proofs were
ported to 64-bit architectures, as a guard that could not be proved; the second, when the assumption that the output fits its buffer was removed. To exclude both, the theorems assume
bounds on the sizes (\cref{sec:theorems}). The overflows are of no practical concern (at one gigabyte per
second, the bit count would take about 36 years to overflow), but they are the kind of defect
that testing cannot reach. On 32-bit architectures neither can occur in the verified code, which holds its input in memory.

The third instance is in a variant of the match
routine that Gzip enables on some RISC-V processors: it compares two bytes at
a time through a cast pointer, which is a misaligned load at odd addresses
and violates C's strict aliasing rule at all addresses. The C-to-Isabelle parser generates guards for
alignment that cannot be proved for it, and the verified code assembles the
value from two byte loads instead.

The proofs also show that one branch of the compressor, a forced flush for
\rsyncable{} when no match and no literal is pending, can never
be taken.
We found no functional defect in Gzip, as one would hope for widely deployed code that has been in use for thirty
years.

\subparagraph*{Bugs in the tools.} When Gzip's address-taken local
variables were restored at the end of P4, AutoCorres2 failed on 64-bit ARM\@. The agent traced the failure to the retrieval of congruence rules from a term net
that ignores types, so that a rule for the wrong heap view was selected.
It wrote a patch of a few lines, with which AutoCorres2's own tests and the
Gzip proofs pass on all architectures. Along the way it found two smaller
bugs in the C-to-Isabelle parser, in the treatment of a character escape and the
range of \texttt{signed char}; neither affects the verified code. Reports with patches for all three have been submitted.

\section{Discussion}\label{sec:discussion}

\subsection{What made the agent effective}

Three things stand out in the transcripts. First, the agent could run the
whole feedback loop on its own: edit, build, read the error, bisect and
test against the system's Gzip. Both of its oracles are mechanical, the
proof assistant for the proofs and the installed program for the behaviour
of the code, so it never had to wait for a human to learn whether a proof or a test
had succeeded. Second, its notes carried work that spans weeks across
compactions, crashes and new sessions. Third, the human's
interventions were short and aimed at what the agent could not decide by
itself: what counts as Gzip's code, which assumptions are acceptable, and
what the documentation may claim. 

\subsection{Proof effort did not limit the result}\label{sec:limit}

The first round-trip theorem (P1) had restrictions that are customary in software verification: one compression level, a simplified extraction of the code in a
single file, raw DEFLATE without the gzip header and checksum, valid input
only, one architecture and an output buffer assumed to be large enough. A
project with a limited budget of proof effort could reasonably have stopped
there. Here, the further phases (\cref{sec:course}) took more than twice as many
agent-active hours as the first phase. %
No request of the human was abandoned
because its proof was too hard. The human did not, however, ask for
properties that would have needed substantial modelling beyond the RFCs
(\cref{sec:human}), or for a tight bound on the compressor's input size
(\cref{sec:theorems}); these were choices of scope, not responses to difficulty.

What limited the result was thus what the human asked for. The agent rarely went beyond its instructions, and it met the standard
it was given only after repeated requests~(\cref{sec:failures}). The demands
that the code follow Gzip's sources, that an assumption be justified or
removed, that an error case be shown impossible, came from the human, often
as a question~(\cref{sec:human}). The theorems may still be
weaker than they could be, since the assumptions were never systematically
minimised.

We draw two conclusions. The first concerns what to aim for. Restrictions such as those of the first phase (P1) are in large part responses to the effort of constructing proofs.
If that effort falls as far as it did here, they are no longer forced by it,
and a verification project can be judged by the strength of its statements about the
code that is deployed.

The second concerns expertise. The human constructed no proofs. The human's experience served to judge what a theorem establishes, and to see where an assumption or the specification weakens it. Validation in this sense had three parts: that the specification is neither too strict
nor too permissive, that no assumption hollows out a theorem and that the
verified code is Gzip's. A checked proof establishes none of these.
Artefacts should therefore be organised so that the part a human must read
is small and clearly marked (\cref{sec:tests}). To what extent agents can support this validation is an open question.

\subsection{What this means for proof assistants}\label{sec:itp}

We make two observations. The first concerns feedback from the proof assistant. The agent waited
for proof checking more than three times as long as the model took to %
\mbox{generate (\cref{sec:volume})}, although it had arranged its work to shorten the waits~(\cref{sec:agent}). An interactive interface
for agents~\cite{pide-mcp}, since released for Isabelle2026, re-checks only
what follows a change. An agent has used it to write a formalisation of
about 85\,000 lines~\cite{traytel-arbitrage}. The report notes that the interface marks proof steps that might not terminate, but it gives no waiting times, so how far the interface reduces the waiting is an open question. Graded~\cite{graded}, a proof assistant with its own logic, is designed
for agents: several of them share one checker, which re-checks each change
before it enters the library.
Since the agent found every proof that was asked of it~(\cref{sec:limit}), we expect that, in verification projects in which agents write the proofs, faster feedback would save more time than stronger proof automation.

The second observation concerns the tools' input language. Most change
rules exist because the C-to-Isabelle parser and AutoCorres2 handle only a subset of C\@. With an agent
doing the work, adapting Gzip's code was cheap, but each adaptation removes
the code that is proved correct one step further from the code that is
deployed, and that the two behave alike is then supported by tests, not established by proof. Extending the tools until the original files can be verified
unchanged would close that gap for every later project.

\subsection{Effort in comparison}\label{sec:effort}

\begin{table}[t]
\centering\small
\setlength{\tabcolsep}{2.7pt}
\caption{Size and effort of some verification projects, as stated in the cited
publications. Line counts follow each source's own convention.
$^*$For the concurrency extension of an earlier kernel.}
\label{tab:comparison}
\begin{tabular}{@{}llll@{}}
\toprule
Project & Verified program & Formalisation & Reported effort\\
\midrule
CompCert~\cite{compcert} & C compiler, in Coq & $\sim$42\,000 lines, Coq & $\sim$3 person-years\\
seL4~\cite{sel4} & 8\,700 lines of C, new & $\sim$200\,000 lines, Isabelle & 20 person-years\\
SHA-256~\cite{appel-sha} & 235 lines of C, existing & 6\,539 lines, Coq & not reported\\
CertiKOS~\cite{certikos} & 6\,500 lines of C/asm, new & $\sim$96\,000 lines, Coq & $\sim$2 person-years$^*$\\
CompCert4Lean~\cite{compcert4lean} & CompCert core, ported & 391\,963 lines, Lean & 6 weeks, 1\,071 messages\\
This work & \NCCodeLines{} lines of C, existing & \NThyLines{} lines, Isabelle & 6 weeks, \NHumanMsgs{} messages\\
\bottomrule
\end{tabular}
\end{table}

\Cref{tab:comparison} places the project next to others. Counted without
comments and blank lines, the verified code is about a third of the size of
the seL4 kernel~\cite{sel4-tocs}, and so is the proof in relation to
seL4's original proof. Unlike seL4 and CertiKOS, which verify new code, the verification of OpenSSL's SHA-256 also starts from deployed C; Gzip is more than ten times larger. The human's
work on the project was a part-time activity alongside other work, so the
calendar times in \cref{tab:comparison} need not be directly comparable. The human's time was not recorded. Even at full time, the six weeks would be less than 0.2 person-years. The linear model of effort that Staples et~al.~\cite{staples-productivity} fitted to nine projects around seL4 predicts five to six person-years for a development of this size. %

The comparison needs qualifications. First, we build on tools whose development
is part of seL4's 20 person-years. Second, the figures compare amounts of proof, not their quality. Our proofs were kept working through many
changes of the code, every proof step checks in under 20 seconds, and the
theories pass the linter checks that the Archive of Formal Proofs~\cite{afp} requires; but no human has reviewed them or built on them. Third, the proofs were
written by a language model, so their length may differ from what a human expert
would have needed. The agent was not asked to keep the proofs short, and we have no measure of how much shorter a hand-written
proof could be. The run-length encoder of \cref{sec:setting} gives a comparison
without these qualifications, as it was verified with the same tools: the code of Gzip is about 45 times larger, the
agent-active time about \NRleTimeRatioApprox{} times longer, %
 and the human's input grew from
seven messages to \NHumanMsgs{}. Time and input thus grew faster than the code.

\subsection{Threats to validity}\label{sec:threats}

This is one run of one project, with one model, one toolchain, which the
human chose, one human, who is
experienced in interactive theorem proving and knew what to ask, and one
program, whose main correctness property is unusually clear. Gzip, zlib, the
RFCs and earlier formalisations of DEFLATE are public and may be part of
the model's training data. We do not know how much of the human's input
was essential, nor how much the outcome would vary between runs or between models; repeating
the project several times and with different models, with the principles of
\cref{sec:human} given at the start, would show this.

The measurements have limits. The transcripts do not record the human's
reading and thinking. The phases, the
classes and the topics were defined after the fact. The classifications
were made by instances of the model under study and checked only by the
human who wrote the messages, who also directed the analysis and is not a
neutral observer of the project. As the messages and the transcripts are not published~(\cref{sec:human}), readers cannot repeat the classification.

\section{Related Work}\label{sec:related}

\subparagraph*{Agent-driven verification projects.}
CompCert4Lean~\cite{compcert4lean} ported the verified compiler core of
CompCert~\cite{compcert} from Coq/Rocq to Lean in about six weeks, with one
human expert directing parallel coding agents. Of the expert's
1\,071 messages, 88.8\,\% concerned workflow and
coordination and only three supplied technical direction. We
agree on the rarity of technical proof direction, but
our share of goal setting, decisions and review is much larger.
The reason is likely the difference between a port, where the
theorems to be proved are given, and a verification in which they have to be chosen.
The comparison is rough, since the two studies divide their messages into different classes.

Anthropic's Frontier Red Team recently reported~\cite{anthropic-fv} about 180 million lines of Rocq proofs that were produced autonomously.
They show that 239 fuzzing entry points of 123 open-source libraries do not crash or
fail an assertion on any input below 64\,MiB, at the level of compiled binaries. Where a proof attempt found a bug, the agent patched the library first. The report
also mentions a proof that a compiled zlib implements a specification of
RFC~1950 that the agent wrote, without details of how the specification was validated. Working on compiled binaries, these proofs do not
trust a compiler, but each covers one architecture only. Our theorems hold for five architectures and are stated at the level of the C source, where they are easier for a human to read, and our specification was tested against Gzip.

Both reports recognise that a proved statement need not be the intended
one. In the port, an audit by agents found 1\,091 theorem statements that the translation had
erased, leaving only \emph{True}; in the fuzzing proofs, every patch was penalised and audited, since a patch can make a program trivially
safe. In the port, each Lean statement could be compared with its original in CompCert, and in the fuzzing proofs the property is the same for every program. For Gzip the reference was the prose of two RFCs and the
behaviour of a program. Tests compared the specification with that behaviour, but whether the theorems state what is intended was for the human to judge~(\cref{sec:limit}). We report what the agent left unexamined until the human asked~(\cref{sec:failures,sec:human}); autonomous work cannot show this.

\subparagraph*{Language models for proofs.} Language models have been used to prove
individual theorems in Isabelle, for example in combination with
Sledgehammer~\cite{thor} or by generating and repairing whole
proofs~\cite{baldur}. In FVEL~\cite{fvel}, a C program is translated by the C-to-Isabelle parser and seL4's AutoCorres; a language model then states a single lemma about the program and proves it.
AutoVerus~\cite{autoverus} has agents produce proof annotations for Rust
code. AutoRocq~\cite{autorocq} is an agent that
proves verification conditions of C programs in Rocq in a loop with the proof assistant, and Kan et~al.~\cite{aria} hand whole lemmas of existing Coq developments to a
general coding agent in a verification harness and report that it proves
all of them. A recent survey~\cite{yang-cacm} names the verification of entire projects as a long-term goal, and the trustworthiness of generated specifications as a key challenge.
These works measure success rates on given lemmas or
programs; our study is of one whole project, including
the choice of what to prove and the human's direction of the agent.

\subparagraph*{Autoformalisation.} The term denotes the automatic
translation of informal mathematics into formal statements and proofs.
Bryant et~al.~\cite{bryant-munkres} had agents formalise large parts of a textbook on topology in over 85\,000 lines of Isabelle/HOL, also through batch builds; a human wrote 129 of the 764 messages in their transcripts. Their review found definitions weaker than intended and theorems that deviate from the textbook. In the wider sense of translating informal input into formal logical
representations~\cite{mensfelt-autoformalization}, our agent
autoformalised RFC~1951 and RFC~1952 when it wrote the specification. Work
on autoformalisation typically measures how many translations are correct
on a benchmark. For a single specification the question is whether it is
the intended one, which we addressed by tests against Gzip~(\cref{sec:tests}).

\subparagraph*{Verification of existing C and of compression.} The C-to-Isabelle parser
and its memory model~\cite{tuch-c-parser} were developed for seL4~\cite{sel4}, whose C code was written together with its proof~\cite{sel4-tocs}. Like ours, the
verifications of OpenSSL's SHA\nobreakdash-256~\cite{appel-sha} and
HMAC~\cite{beringer-hmac} start from deployed~C; they use the Verified Software Toolchain~\cite{vst-floyd}, a verifier of C programs in Coq. Senjak and
Hofmann specified DEFLATE and verified an implementation written in
Coq~\cite{senjak-deflate}; Carlsson and R\"onning~\cite{cakeml-deflate} reached an executable
DEFLATE-like compressor with HOL4 and CakeML~\cite{cakeml}; Blanchette mechanised the optimality
of Huffman's algorithm~\cite{blanchette-huffman}. On the side of existing code, Cuoq~\cite{frama-c-zlib} began an analysis of zlib's
decompressor with Frama-C~\cite{frama-c-cacm}, and the report cited
above~\cite{anthropic-fv} covers the compiled binaries of zlib and
another compression library, LZO. We are not aware of a
previous verification of Gzip's C code, or of a source-level verification
of a deployed DEFLATE compressor.

\section{Conclusion}\label{sec:conclusion}

An AI coding agent verified the compressor and the decompressor of Gzip
against the RFCs, in C code that follows Gzip's sources, within six weeks.
It wrote a development of \NThyLines{}~lines of Isabelle. The human read
the specification and the statements of the main theorems, but did not review the
proofs. Extensive tests found no difference between the behaviour of the verified code and that of Gzip. Along the way, the work uncovered dead code and three
instances of undefined behaviour in Gzip and three bugs in the verification tools.

The human contributed \NHumanMsgs{} short messages,
which concerned what was verified, how faithful the code should be to the
original, which assumptions were acceptable and what could be claimed; none of them named
a proof technique, an invariant or a tactic. In
this project the proofs were not the obstacle: no request failed because
its proof was too hard. The human's requests
and questions took the verified artefact well beyond the restrictions that past verification
projects have accepted to save proof effort.

If this holds beyond one case, proof effort is no longer a reason to restrict what is verified, and
a convenient assumption or a simplified version of the code has to be
justified on other grounds. The expertise required of the human then shifts from writing proofs to choosing the right theorems and recognising those that are weaker than intended. Two tasks of a proof assistant become more important: checking an agent's proofs quickly, with informative feedback, and displaying
statements clearly to a human. Whether the human's part can be reduced,
and how reproducible such a project is, cannot be answered from a single case.

\section*{Disclosure of AI Use}\label{sec:disclosure}

Generative AI is the subject and the method of this work; its use and its
cost are described in \cref{sec:setting,sec:process,sec:human}. Claude Code
(mainly Claude Opus~5.5) produced the
artefact, the analysis scripts and the classification of the
messages. The human reviewed the specification, the statements of the main
theorems, the change rules and the documentation, but not the proofs, whose
correctness rests on Isabelle. The work was done under a regular subscription, without funding from the provider or privileged access. The text of this paper was drafted by its author from the
project's internal documentation, revised in dialogue with the agent, and
reviewed by the author, who takes full responsibility for its content.

\bibliography{paper}

\end{document}

%% file: generated/metrics-macros.tex
\newcommand{\NSessions}{26}
\newcommand{\NSubagentRuns}{29}
\newcommand{\NHumanMsgs}{416}
\newcommand{\NHumanWords}{5\,127}
\newcommand{\NHumanWordsMedian}{7.5}
\newcommand{\NHumanWordsMax}{141}
\newcommand{\NShellCalls}{10\,632}
\newcommand{\NShellPct}{90}
\newcommand{\NFileEditCmdsApprox}{4\,200}
\newcommand{\NBuiltinEditCallsApprox}{190}
\newcommand{\NPideCalls}{105}
\newcommand{\NIsabelleCmdsApprox}{1\,800}
\newcommand{\NMemoryFiles}{23}
\newcommand{\NRleTimeRatioApprox}{140}
\newcommand{\NToolCalls}{11\,836}
\newcommand{\NActiveHours}{171}
\newcommand{\NModelHours}{35}
\newcommand{\NCheckHours}{122}
\newcommand{\NOtherToolHours}{14}
\newcommand{\NModelPct}{20}
\newcommand{\NCheckPct}{71}
\newcommand{\NCompactions}{37}
\newcommand{\NLongestAutonomous}{11.1}
\newcommand{\NAutonomousShare}{77}
\newcommand{\NOutputTokensM}{13.5}
\newcommand{\NCacheReadTokensB}{5.08}

%% file: generated/outcome-macros.tex
\newcommand{\NThyLines}{72\,444}
\newcommand{\NLemmas}{2\,329}
\newcommand{\NTestLines}{2\,155}
\newcommand{\NCommits}{28}

%% file: generated/fidelity-macros.tex
\newcommand{\NCCodeLines}{2\,724}
\newcommand{\NCUnchangedPct}{67}
\newcommand{\NCComparedLines}{2\,352}
\newcommand{\NCUnchangedLines}{1\,586}

%% file: generated/labels-macros.tex
\newcommand{\NKwRestart}{12}
\newcommand{\NDirectingMsgPct}{62}
\newcommand{\NDirectingWordPct}{79}
\newcommand{\NDirectingWords}{4\,029}

%% file: generated/cost-macros.tex
\newcommand{\NCostTotal}{1\,732}

%% file: generated/pelle-macros.tex
\newcommand{\NPelleJobs}{264}
\newcommand{\NPelleCoreHours}{929}

%% file: generated/agreement-macros.tex
\newcommand{\NLabelUnanimous}{381}
\newcommand{\NLabelMajority}{27}
\newcommand{\NLabelKappa}{0.95}

%% file: generated/topics-macros.tex
\newcommand{\NTopicJudged}{258}
\newcommand{\NTopicUnanimous}{246}
\newcommand{\NTopicMajority}{12}
\newcommand{\NTopicKappa}{0.96}
\newcommand{\NTopX}{18}
\newcommand{\NTopS}{52}
\newcommand{\NTopC}{38}

%% file: generated/phases-macros.tex
\newcommand{\NPhaseFiveMsgs}{84}
\newcommand{\NPhaseFiveHours}{12}

%% file: generated/zip_round_trip.tex
\begin{isabelle}
\isakeywordONE{theorem}\isamarkupfalse%
\ zip{\isacharunderscore}{\kern0pt}round{\isacharunderscore}{\kern0pt}trip{\isacharcolon}{\kern0pt}\isanewline
\ \ \isakeywordTWO{assumes}\ {\isachardoublequoteopen}bytes{\isacharunderscore}{\kern0pt}at\ s\ p\ inp{\isachardoublequoteclose}\ \isakeywordTWO{and}\ {\isachardoublequoteopen}unat\ n\ {\isacharequal}{\kern0pt}\ length\ inp{\isachardoublequoteclose}\ \isakeywordTWO{and}\ {\isachardoublequoteopen}length\ inp\ {\isacharless}{\kern0pt}\ {\isadigit{2}}\ {\isacharcircum}{\kern0pt}\ {\isadigit{5}}{\isadigit{9}}{\isachardoublequoteclose}\isanewline
\ \ \ \ \isakeywordTWO{and}\ {\isachardoublequoteopen}rsync{\isacharunderscore}{\kern0pt}{\isacharprime}{\kern0pt}{\isacharprime}{\kern0pt}\ s\ {\isasymnoteq}\ {\isadigit{0}}\ {\isasymlongrightarrow}\ length\ inp\ {\isacharless}{\kern0pt}\ {\isadigit{2}}\ {\isacharcircum}{\kern0pt}\ {\isadigit{5}}{\isadigit{4}}{\isachardoublequoteclose}\ \isakeywordTWO{and}\ {\isachardoublequoteopen}zip{\isacharunderscore}{\kern0pt}mem\ s\ p\ inp\ nm\ name\ out\ cap\ work{\isachardoublequoteclose}\isanewline
\ \ \ \ \isakeywordTWO{and}\ {\isachardoublequoteopen}etabs{\isacharunderscore}{\kern0pt}ok\ s{\isachardoublequoteclose}\ \isakeywordTWO{and}\ {\isachardoublequoteopen}descs{\isacharunderscore}{\kern0pt}ok\ s{\isachardoublequoteclose}\ \isakeywordTWO{and}\ {\isachardoublequoteopen}ct{\isacharunderscore}{\kern0pt}ready\ s{\isachardoublequoteclose}\isanewline
\ \ \ \ \isakeywordTWO{and}\ {\isachardoublequoteopen}sint\ {\isacharparenleft}{\kern0pt}level{\isacharunderscore}{\kern0pt}{\isacharprime}{\kern0pt}{\isacharprime}{\kern0pt}\ s{\isacharparenright}{\kern0pt}\ {\isasymin}\ {\isacharbraceleft}{\kern0pt}{\isadigit{1}}{\isachardot}{\kern0pt}{\isachardot}{\kern0pt}{\isadigit{9}}{\isacharbraceright}{\kern0pt}{\isachardoublequoteclose}\ \isakeywordTWO{and}\ {\isachardoublequoteopen}name{\isacharunderscore}{\kern0pt}ok\ s\ nm\ name{\isachardoublequoteclose}\isanewline
\ \ \isakeywordTWO{shows}\ {\isachardoublequoteopen}zip{\isacharprime}{\kern0pt}\ p\ n\ out\ cap\ work\ nm\ stamp\ {\isasymbullet}\ s\ {\isasymlbrace}{\isasymlambda}r\ t{\isachardot}{\kern0pt}\ r\ {\isacharequal}{\kern0pt}\ Result\ {\isadigit{0}}\ {\isasymand}\isanewline
\ \ \ \ {\isacharparenleft}{\kern0pt}{\isasymexists}cs{\isachardot}{\kern0pt}\ gunzip\ cs\ {\isacharequal}{\kern0pt}\ Some\ {\isacharparenleft}{\kern0pt}inp{\isacharcomma}{\kern0pt}\ length\ cs{\isacharparenright}{\kern0pt}\ {\isasymand}\isanewline
\ \ \ \ length\ cs\ {\isasymle}\ zip{\isacharunderscore}{\kern0pt}bound\ {\isacharparenleft}{\kern0pt}rsync{\isacharunderscore}{\kern0pt}{\isacharprime}{\kern0pt}{\isacharprime}{\kern0pt}\ s{\isacharparenright}{\kern0pt}\ inp\ nm\ name\ {\isasymand}\isanewline
\ \ \ \ unat\ {\isacharparenleft}{\kern0pt}gz{\isacharunderscore}{\kern0pt}dst{\isacharunderscore}{\kern0pt}len{\isacharunderscore}{\kern0pt}{\isacharprime}{\kern0pt}{\isacharprime}{\kern0pt}\ t{\isacharparenright}{\kern0pt}\ {\isacharequal}{\kern0pt}\ min\ {\isacharparenleft}{\kern0pt}length\ cs{\isacharparenright}{\kern0pt}\ {\isacharparenleft}{\kern0pt}unat\ cap{\isacharparenright}{\kern0pt}\ {\isasymand}\isanewline
\ \ \ \ {\isacharparenleft}{\kern0pt}gz{\isacharunderscore}{\kern0pt}dst{\isacharunderscore}{\kern0pt}overflow{\isacharunderscore}{\kern0pt}{\isacharprime}{\kern0pt}{\isacharprime}{\kern0pt}\ t\ {\isasymnoteq}\ {\isadigit{0}}\ {\isasymlongleftrightarrow}\ unat\ cap\ {\isacharless}{\kern0pt}\ length\ cs{\isacharparenright}{\kern0pt}\ {\isasymand}\isanewline
\ \ \ \ {\isacharparenleft}{\kern0pt}{\isasymforall}j\ {\isacharless}{\kern0pt}\ min\ {\isacharparenleft}{\kern0pt}length\ cs{\isacharparenright}{\kern0pt}\ {\isacharparenleft}{\kern0pt}unat\ cap{\isacharparenright}{\kern0pt}{\isachardot}{\kern0pt}\ heap{\isacharunderscore}{\kern0pt}w{\isadigit{8}}\ t\ {\isacharparenleft}{\kern0pt}out\ {\isacharplus}{\kern0pt}\isactrlsub p\ int\ j{\isacharparenright}{\kern0pt}\ {\isacharequal}{\kern0pt}\ cs\ {\isacharbang}{\kern0pt}\ j{\isacharparenright}{\kern0pt}\ {\isasymand}\isanewline
\ \ \ \ {\isacharparenleft}{\kern0pt}{\isasymforall}s{\isacharprime}{\kern0pt}\ q\ n{\isacharprime}{\kern0pt}\ outp\ cap{\isacharprime}{\kern0pt}\ work{\isacharprime}{\kern0pt}{\isachardot}{\kern0pt}\ unzip{\isacharunderscore}{\kern0pt}pre\ s{\isacharprime}{\kern0pt}\ q\ cs\ n{\isacharprime}{\kern0pt}\ outp\ cap{\isacharprime}{\kern0pt}\ work{\isacharprime}{\kern0pt}\ {\isasymlongrightarrow}\isanewline
\ \ \ \ \ \ \ unzip{\isacharprime}{\kern0pt}\ q\ n{\isacharprime}{\kern0pt}\ outp\ cap{\isacharprime}{\kern0pt}\ work{\isacharprime}{\kern0pt}\ {\isasymbullet}\ s{\isacharprime}{\kern0pt}\ {\isasymlbrace}{\isasymlambda}r{\isacharprime}{\kern0pt}\ t{\isacharprime}{\kern0pt}{\isachardot}{\kern0pt}\isanewline
\ \ \ \ \ \ \ \ \ r{\isacharprime}{\kern0pt}\ {\isacharequal}{\kern0pt}\ Result\ {\isadigit{0}}\ {\isasymand}\ unat\ {\isacharparenleft}{\kern0pt}gz{\isacharunderscore}{\kern0pt}dst{\isacharunderscore}{\kern0pt}len{\isacharunderscore}{\kern0pt}{\isacharprime}{\kern0pt}{\isacharprime}{\kern0pt}\ t{\isacharprime}{\kern0pt}{\isacharparenright}{\kern0pt}\ {\isacharequal}{\kern0pt}\ min\ {\isacharparenleft}{\kern0pt}length\ inp{\isacharparenright}{\kern0pt}\ {\isacharparenleft}{\kern0pt}unat\ cap{\isacharprime}{\kern0pt}{\isacharparenright}{\kern0pt}\ {\isasymand}\isanewline
\ \ \ \ \ \ \ \ \ {\isacharparenleft}{\kern0pt}gz{\isacharunderscore}{\kern0pt}dst{\isacharunderscore}{\kern0pt}overflow{\isacharunderscore}{\kern0pt}{\isacharprime}{\kern0pt}{\isacharprime}{\kern0pt}\ t{\isacharprime}{\kern0pt}\ {\isasymnoteq}\ {\isadigit{0}}\ {\isasymlongleftrightarrow}\ unat\ cap{\isacharprime}{\kern0pt}\ {\isacharless}{\kern0pt}\ length\ inp{\isacharparenright}{\kern0pt}\ {\isasymand}\isanewline
\ \ \ \ \ \ \ \ \ {\isacharparenleft}{\kern0pt}{\isasymforall}j\ {\isacharless}{\kern0pt}\ min\ {\isacharparenleft}{\kern0pt}length\ inp{\isacharparenright}{\kern0pt}\ {\isacharparenleft}{\kern0pt}unat\ cap{\isacharprime}{\kern0pt}{\isacharparenright}{\kern0pt}{\isachardot}{\kern0pt}\ heap{\isacharunderscore}{\kern0pt}w{\isadigit{8}}\ t{\isacharprime}{\kern0pt}\ {\isacharparenleft}{\kern0pt}outp\ {\isacharplus}{\kern0pt}\isactrlsub p\ int\ j{\isacharparenright}{\kern0pt}\ {\isacharequal}{\kern0pt}\ inp\ {\isacharbang}{\kern0pt}\ j{\isacharparenright}{\kern0pt}{\isasymrbrace}{\isacharparenright}{\kern0pt}{\isacharparenright}{\kern0pt}{\isasymrbrace}{\isachardoublequoteclose}%
\end{isabelle}%

%% file: generated/size-table.tex
\begin{tabular}{@{}lrrrr@{}}
\toprule
Part & Theories & Lines & Theorems & Definitions\\
\midrule
specification (\texttt{proofs/spec}) & 9 & 3\,101 & 160 & 132\\
decompressor (\texttt{proofs/unzip}) & 45 & 37\,216 & 1\,089 & 281\\
compressor (\texttt{proofs/zip}) & 23 & 29\,090 & 834 & 279\\
translation, round trip, program start (top level) & 4 & 1\,728 & 160 & 13\\
validation (\texttt{validation}) & 2 & 1\,309 & 86 & 36\\
\midrule
total & 83 & 72\,444 & 2\,329 & 741\\
\bottomrule
\end{tabular}

%% file: generated/phases-table.tex
\setlength{\tabcolsep}{3.7pt}%
\begin{tabular}{@{}llrrrrrrrrr@{}}
\toprule
& Work & Hours & Msgs & T & D & R & Q & G & O & I\\
\midrule
P1 & First round trip, at compression level 1 & 52 & 37 & 1 & 2 & 0 & 4 & 22 & 6 & 2\\
P2 & All levels, release 1.15, tests, repository & 21 & 91 & 30 & 16 & 17 & 16 & 7 & 3 & 2\\
P3 & Architectures, gzip file format, options, any input & 60 & 131 & 11 & 18 & 9 & 22 & 41 & 29 & 1\\
P4 & Fidelity: Gzip's sources restored, output overflow & 25 & 73 & 13 & 17 & 8 & 5 & 24 & 6 & 0\\
P5 & Tests; further theorems & 12 & 84 & 13 & 26 & 16 & 14 & 11 & 1 & 3\\
\midrule
& total & 171 & 416 & 68 & 79 & 50 & 61 & 105 & 45 & 8\\
\bottomrule
\end{tabular}

%% file: generated/labels-table.tex
\begin{tabular}{@{}llrrrrr@{}}
\toprule
Class & & Msgs & \% & Words & Med. & Hours\\
\midrule
T & task & 68 & 16 & 1\,498 & 17 & 24\\
D & decision & 79 & 19 & 497 & 3 & 37\\
R & review & 50 & 12 & 1\,012 & 19 & 4\\
Q & question & 61 & 15 & 1\,022 & 15 & 2\\
G & go-ahead & 105 & 25 & 435 & 2 & 66\\
O & operations & 45 & 11 & 625 & 10 & 37\\
I & interrupt & 8 & 2 & 38 & 4 & 0\\
\midrule
& total & 416 & 100 & 5\,127 & 7.5 & 171\\
\bottomrule
\end{tabular}

%% file: generated/topics-table.tex
\begin{tabular}{@{}lrrrrr@{}}
\toprule
Topic & T & D & R & Q & all\\
\midrule
proof method & 0 & 0 & 0 & 0 & 0\\
proof structure, text & 8 & 8 & 5 & 1 & 22\\
theorems, scope & 11 & 22 & 4 & 15 & 52\\
C code & 8 & 12 & 8 & 10 & 38\\
tests & 9 & 8 & 3 & 4 & 24\\
documentation & 28 & 25 & 26 & 16 & 95\\
tools, process & 4 & 4 & 4 & 15 & 27\\
\midrule
total & 68 & 79 & 50 & 61 & 258\\
\bottomrule
\end{tabular}

%% file: main.bbl
\begin{thebibliography}{10}

\bibitem{afp}
{Archive of Formal Proofs}.
\newblock \url{https://www.isa-afp.org}, 2026.
\newblock ISSN 2150-914X.

\bibitem{claudecode}
{Anthropic}.
\newblock {Claude Code}.
\newblock \url{https://claude.com/claude-code}, 2026.

\bibitem{appel-sha}
Andrew~W. Appel.
\newblock Verification of a cryptographic primitive: {SHA-256}.
\newblock {\em ACM Transactions on Programming Languages and Systems},
  37(2):7:1--7:31, 2015.
\newblock \href {https://doi.org/10.1145/2701415} {\path{doi:10.1145/2701415}}.

\bibitem{frama-c-cacm}
Patrick Baudin, Fran{\c{c}}ois Bobot, David B{\"u}hler, Lo{\"i}c Correnson,
  Florent Kirchner, Nikolai Kosmatov, Andr{\'e} Maroneze, Valentin Perrelle,
  Virgile Prevosto, Julien Signoles, and Nicky Williams.
\newblock The dogged pursuit of bug-free {C} programs: The {Frama-C} software
  analysis platform.
\newblock {\em Communications of the ACM}, 64(8):56--68, 2021.
\newblock \href {https://doi.org/10.1145/3470569} {\path{doi:10.1145/3470569}}.

\bibitem{beringer-hmac}
Lennart Beringer, Adam Petcher, Katherine~Q. Ye, and Andrew~W. Appel.
\newblock Verified correctness and security of {OpenSSL} {HMAC}.
\newblock In {\em 24th USENIX Security Symposium}, pages 207--221. USENIX
  Association, 2015.

\bibitem{blanchette-huffman}
Jasmin~Christian Blanchette.
\newblock Proof pearl: Mechanizing the textbook proof of {H}uffman's algorithm.
\newblock {\em Journal of Automated Reasoning}, 43(1):1--18, 2009.
\newblock \href {https://doi.org/10.1007/s10817-009-9116-y}
  {\path{doi:10.1007/s10817-009-9116-y}}.

\bibitem{autocorres2}
Matthew Brecknell, David Greenaway, Johannes H{\"o}lzl, Fabian Immler, Gerwin
  Klein, Rafal Kolanski, Japheth Lim, Michael Norrish, Norbert Schirmer,
  Salomon Sickert, Thomas Sewell, Harvey Tuch, and Simon Wimmer.
\newblock {AutoCorres2}.
\newblock {\em Archive of Formal Proofs}, 2024.
\newblock \url{https://isa-afp.org/entries/AutoCorres2.html}, Formal proof
  development.

\bibitem{bryant-munkres}
Dustin Bryant, Jonathan~Juli{\'a}n {Huerta y Munive}, Cezary Kaliszyk, and
  Josef Urban.
\newblock {Munkres}' general topology autoformalized in {Isabelle/HOL}.
\newblock arXiv:2604.07455v1, 2026.
\newblock \href {https://doi.org/10.48550/arXiv.2604.07455}
  {\path{doi:10.48550/arXiv.2604.07455}}.

\bibitem{vst-floyd}
Qinxiang Cao, Lennart Beringer, Samuel Gruetter, Josiah Dodds, and Andrew~W.
  Appel.
\newblock {VST-Floyd}: A separation logic tool to verify correctness of {C}
  programs.
\newblock {\em Journal of Automated Reasoning}, 61(1--4):367--422, 2018.
\newblock \href {https://doi.org/10.1007/s10817-018-9457-5}
  {\path{doi:10.1007/s10817-018-9457-5}}.

\bibitem{cakeml-deflate}
Eric Carlsson and Li~R{\"o}nning.
\newblock A {D}eflate-like compressor in {HOL}: Creating executable binaries
  using {CakeML}.
\newblock Master's thesis, Chalmers University of Technology, 2022.
\newblock
  \url{https://odr.chalmers.se/items/6f6a4d5f-7e6a-44b9-9f89-b0fad75d3f20}.

\bibitem{frama-c-zlib}
Pascal Cuoq.
\newblock Formally verifying zlib.
\newblock Frama-C blog,
  \url{https://frama-c.com/2012/12/06/Formally-verifying-zlib.html}, 2012.

\bibitem{rfc1951}
L.~Peter Deutsch.
\newblock {DEFLATE} compressed data format specification version 1.3.
\newblock RFC 1951, 1996.
\newblock \href {https://doi.org/10.17487/RFC1951}
  {\path{doi:10.17487/RFC1951}}.

\bibitem{rfc1952}
L.~Peter Deutsch.
\newblock {GZIP} file format specification version 4.3.
\newblock RFC 1952, 1996.
\newblock \href {https://doi.org/10.17487/RFC1952}
  {\path{doi:10.17487/RFC1952}}.

\bibitem{rfc1950}
L.~Peter Deutsch and Jean-Loup Gailly.
\newblock {ZLIB} compressed data format specification version 3.3.
\newblock RFC 1950, 1996.
\newblock \href {https://doi.org/10.17487/RFC1950}
  {\path{doi:10.17487/RFC1950}}.

\bibitem{baldur}
Emily First, Markus~N. Rabe, Talia Ringer, and Yuriy Brun.
\newblock Baldur: Whole-proof generation and repair with large language models.
\newblock In {\em ESEC/FSE}, pages 1229--1241, 2023.
\newblock \href {https://doi.org/10.1145/3611643.3616243}
  {\path{doi:10.1145/3611643.3616243}}.

\bibitem{gzip}
{Free Software Foundation}.
\newblock {GNU} {G}zip, version 1.15.
\newblock \url{https://www.gnu.org/software/gzip/}, 2026.
\newblock Git tag \texttt{v1.15}, commit \texttt{e6263160},
  \url{https://git.savannah.gnu.org/cgit/gzip.git}.

\bibitem{gnulib}
{Free Software Foundation}.
\newblock Gnulib: The {GNU} portability library.
\newblock \url{https://www.gnu.org/software/gnulib/}, 2026.
\newblock Commit \texttt{331c8d06}, the version used by Gzip~1.15.

\bibitem{autocorres-pldi14}
David Greenaway, Japheth Lim, June Andronick, and Gerwin Klein.
\newblock Don't sweat the small stuff: Formal verification of {C} code without
  the pain.
\newblock In {\em PLDI}, pages 429--439, 2014.
\newblock \href {https://doi.org/10.1145/2594291.2594296}
  {\path{doi:10.1145/2594291.2594296}}.

\bibitem{certikos}
Ronghui Gu, Zhong Shao, Hao Chen, Xiongnan~(Newman) Wu, Jieung Kim, Vilhelm
  Sj{\"o}berg, and David Costanzo.
\newblock {CertiKOS}: An extensible architecture for building certified
  concurrent {OS} kernels.
\newblock In {\em OSDI}, pages 653--669, 2016.

\bibitem{thor}
Albert~Qiaochu Jiang, Wenda Li, Szymon Tworkowski, Konrad Czechowski, Tomasz
  Odrzyg{\'o}{\'z}d{\'z}, Piotr Mi{\l}o{\'s}, Yuhuai Wu, and Mateja Jamnik.
\newblock Thor: Wielding hammers to integrate language models and automated
  theorem provers.
\newblock In {\em NeurIPS}, pages 8360--8373, 2022.
\newblock \href {https://doi.org/10.52202/068431-0608}
  {\path{doi:10.52202/068431-0608}}.

\bibitem{aria}
Shuangxiang Kan, Shuanglong Kan, and Sebastian Ertel.
\newblock Harnessing code agents for automatic software verification.
\newblock arXiv:2607.06341v1, 2026.
\newblock \href {https://doi.org/10.48550/arXiv.2607.06341}
  {\path{doi:10.48550/arXiv.2607.06341}}.

\bibitem{pide-mcp}
Kevin Kappelmann.
\newblock {PIDE MCP}: Connecting {AI} agents to {Isabelle}.
\newblock Preprint, Zenodo, 2026.
\newblock Extended version of a paper at the Workshop on Artificial
  Intelligence for Mathematics, CICM 2026.
\newblock \href {https://doi.org/10.5281/zenodo.22726567}
  {\path{doi:10.5281/zenodo.22726567}}.

\bibitem{sel4-tocs}
Gerwin Klein, June Andronick, Kevin Elphinstone, Toby Murray, Thomas Sewell,
  Rafal Kolanski, and Gernot Heiser.
\newblock Comprehensive formal verification of an {OS} microkernel.
\newblock {\em ACM Transactions on Computer Systems}, 32(1):2:1--2:70, 2014.
\newblock \href {https://doi.org/10.1145/2560537} {\path{doi:10.1145/2560537}}.

\bibitem{sel4}
Gerwin Klein, Kevin Elphinstone, Gernot Heiser, June Andronick, David Cock,
  Philip Derrin, Dhammika Elkaduwe, Kai Engelhardt, Rafal Kolanski, Michael
  Norrish, Thomas Sewell, Harvey Tuch, and Simon Winwood.
\newblock {seL4}: Formal verification of an {OS} kernel.
\newblock In {\em SOSP}, pages 207--220, 2009.
\newblock \href {https://doi.org/10.1145/1629575.1629596}
  {\path{doi:10.1145/1629575.1629596}}.

\bibitem{cakeml}
Ramana Kumar, Magnus~O. Myreen, Michael Norrish, and Scott Owens.
\newblock {CakeML}: A verified implementation of {ML}.
\newblock In {\em POPL}, pages 179--191, 2014.
\newblock \href {https://doi.org/10.1145/2535838.2535841}
  {\path{doi:10.1145/2535838.2535841}}.

\bibitem{compcert}
Xavier Leroy.
\newblock Formal verification of a realistic compiler.
\newblock {\em Communications of the ACM}, 52(7):107--115, 2009.
\newblock \href {https://doi.org/10.1145/1538788.1538814}
  {\path{doi:10.1145/1538788.1538814}}.

\bibitem{fvel}
Xiaohan Lin, Qingxing Cao, Yinya Huang, Haiming Wang, Jianqiao Lu, Zhengying
  Liu, Linqi Song, and Xiaodan Liang.
\newblock {FVEL}: Interactive formal verification environment with large
  language models via theorem proving.
\newblock In {\em NeurIPS}, pages 54932--54946, 2024.
\newblock \href {https://doi.org/10.52202/079017-1742}
  {\path{doi:10.52202/079017-1742}}.

\bibitem{anthropic-fv}
Keane Lucas, Aengus Lynch, Luna Tong, Luke Champine, Zygi Straznickas, Dino
  Distefano, Harshikaa Agrawal, et~al.
\newblock {LLMs} are making formal software verification feasible at a much
  larger scale.
\newblock Anthropic, Frontier Red Team,
  \url{https://www.anthropic.com/research/formal-verification}, 22~October
  2026.

\bibitem{isabelle-linter}
Yecine Megdiche, Fabian Huch, and Lukas Stevens.
\newblock A linter for {Isabelle}: Implementation and evaluation.
\newblock Isabelle Workshop 2022, arXiv:2207.10424v1, 2022.
\newblock \href {https://doi.org/10.48550/arXiv.2207.10424}
  {\path{doi:10.48550/arXiv.2207.10424}}.

\bibitem{mensfelt-autoformalization}
Agnieszka Mensfelt, David~Tena Cucala, Santiago Franco, Angeliki
  Koutsoukou-Argyraki, Vince Trencsenyi, and Kostas Stathis.
\newblock Towards a common framework for autoformalization.
\newblock {\em Proceedings of the AAAI Conference on Artificial Intelligence},
  40(48):40971--40980, 2026.
\newblock arXiv:2509.09810.
\newblock \href {https://doi.org/10.1609/aaai.v40i48.42132}
  {\path{doi:10.1609/aaai.v40i48.42132}}.

\bibitem{graded}
Dominic~P. Mulligan.
\newblock Graded: A theorem prover for higher-order logic.
\newblock \url{https://github.com/DominicPM/graded-releases}, 2026.
\newblock Announced on the Isabelle users mailing list, 20 December 2026.

\bibitem{isabelle}
Tobias Nipkow, Lawrence~C. Paulson, and Markus Wenzel.
\newblock {\em {Isabelle/HOL}: A Proof Assistant for Higher-Order Logic},
  volume 2283 of {\em LNCS}.
\newblock Springer, 2002.
\newblock \href {https://doi.org/10.1007/3-540-45949-9}
  {\path{doi:10.1007/3-540-45949-9}}.

\bibitem{senjak-deflate}
Christoph-Simon Senjak and Martin Hofmann.
\newblock An implementation of {D}eflate in {C}oq.
\newblock In {\em FM 2016: Formal Methods}, volume 9995 of {\em LNCS}, pages
  612--627. Springer, 2016.
\newblock \href {https://doi.org/10.1007/978-3-319-48989-6_37}
  {\path{doi:10.1007/978-3-319-48989-6_37}}.

\bibitem{sewell-tv}
Thomas Sewell, Magnus~O. Myreen, and Gerwin Klein.
\newblock Translation validation for a verified {OS} kernel.
\newblock In {\em PLDI}, pages 471--482, 2013.
\newblock \href {https://doi.org/10.1145/2491956.2462183}
  {\path{doi:10.1145/2491956.2462183}}.

\bibitem{staples-productivity}
Mark Staples, Ross Jeffery, June Andronick, Toby Murray, Gerwin Klein, and
  Rafal Kolanski.
\newblock Productivity for proof engineering.
\newblock In {\em Proceedings of the 8th ACM/IEEE International Symposium on
  Empirical Software Engineering and Measurement (ESEM 2014)}, pages
  15:1--15:4. ACM, 2014.
\newblock \href {https://doi.org/10.1145/2652524.2652551}
  {\path{doi:10.1145/2652524.2652551}}.

\bibitem{traytel-arbitrage}
Dmitriy Traytel.
\newblock A summer with {Claude} and relative arbitrage.
\newblock Blog post on \emph{Machine Logic},
  \url{https://lawrencecpaulson.github.io/2026/10/26/Relative_arbitrage.html},
  26~October 2026.

\bibitem{autorocq}
Haoxin Tu, Huan Zhao, Yahui Song, Mehtab Zafar, Ruijie Meng, and Abhik
  Roychoudhury.
\newblock Agentic verification of software systems.
\newblock {\em Proceedings of the ACM on Software Engineering},
  3(FSE):3558--3581, 2026.
\newblock \href {https://doi.org/10.1145/3808164} {\path{doi:10.1145/3808164}}.

\bibitem{tuch-c-parser}
Harvey Tuch, Gerwin Klein, and Michael Norrish.
\newblock Types, bytes, and separation logic.
\newblock In {\em POPL}, pages 97--108, 2007.
\newblock \href {https://doi.org/10.1145/1190216.1190234}
  {\path{doi:10.1145/1190216.1190234}}.

\bibitem{compcert4lean}
Cong Wang, Zhiyang Chen, Fan Long, and Martin Rinard.
\newblock {CompCert4Lean}: Porting a verified {C} compiler to {L}ean in six
  weeks with parallel coding agents.
\newblock arXiv:2611.21084v1, 2026.
\newblock \href {https://doi.org/10.48550/arXiv.2611.21084}
  {\path{doi:10.48550/arXiv.2611.21084}}.

\bibitem{autoverus}
Chenyuan Yang, Xuheng Li, Md~Rakib~Hossain Misu, Jianan Yao, Weidong Cui, Yeyun
  Gong, Chris Hawblitzel, Shuvendu Lahiri, Jacob~R. Lorch, Shuai Lu, Fan Yang,
  Ziqiao Zhou, and Shan Lu.
\newblock {AutoVerus}: Automated proof generation for {R}ust code.
\newblock {\em Proceedings of the ACM on Programming Languages},
  9(OOPSLA2):3454--3482, 2025.
\newblock \href {https://doi.org/10.1145/3763174} {\path{doi:10.1145/3763174}}.

\bibitem{yang-cacm}
Kaiyu Yang, Gabriel Poesia, Jingxuan He, Wenda Li, Kristin Lauter, Swarat
  Chaudhuri, and Dawn Song.
\newblock Formal reasoning meets {LLMs}: Toward {AI} for mathematics and
  verification.
\newblock {\em Communications of the ACM}, 69(3):66--73, 2026.
\newblock \href {https://doi.org/10.1145/3750038} {\path{doi:10.1145/3750038}}.

\end{thebibliography}
